\documentclass[10pt,twocolumn,letterpaper]{article}
\usepackage[margin=0.75in,columnsep=0.3in]{geometry}

\usepackage{newtxtext,newtxmath}           %
\usepackage{iftex}
\ifTUTeX
\else
\usepackage[T1]{fontenc}
\usepackage[scaled=0.92]{helvet}
\fi
\usepackage{sansmath}
\usepackage{booktabs}
\usepackage{array}
\usepackage{multirow}
\usepackage{graphicx}
\usepackage{amsmath}
\usepackage{xcolor}
\usepackage{tikz}
\usetikzlibrary{positioning,arrows.meta,fit,calc,backgrounds,
                decorations.pathreplacing,patterns,shapes.misc}
\usepackage[ruled,vlined,linesnumbered]{algorithm2e}
\usepackage[switch,mathlines]{lineno}

\usepackage[hidelinks]{hyperref}
\usepackage{cleveref}
\crefname{figure}{Figure}{Figures}\Crefname{figure}{Figure}{Figures}
\crefname{table}{Table}{Tables}\Crefname{table}{Table}{Tables}
\crefname{algocf}{Algorithm}{Algorithms}\Crefname{algocf}{Algorithm}{Algorithms}
\crefname{algorithm}{Algorithm}{Algorithms}\Crefname{algorithm}{Algorithm}{Algorithms}
\crefname{equation}{Eq.}{Eqs.}\Crefname{equation}{Eq.}{Eqs.}

\definecolor{hbmD}{HTML}{1F7A8C}   \definecolor{hbmF}{HTML}{D5EEF2}
\definecolor{ddrD}{HTML}{C0661B}   \definecolor{ddrF}{HTML}{FCE6D2}
\definecolor{cmpD}{HTML}{4A8A35}   \definecolor{cmpF}{HTML}{E1F0D8}
\definecolor{ctlD}{HTML}{5B4FA8}   \definecolor{ctlF}{HTML}{E9E6F5}
\definecolor{h2dC}{HTML}{2457C5}   %
\definecolor{d2hC}{HTML}{8E3A9E}   %
\definecolor{badD}{HTML}{B03030}   \definecolor{badF}{HTML}{F8DADA}
\definecolor{bgA}{HTML}{F3F4F6}    %
\definecolor{inkS}{HTML}{555555}   %

\tikzset{
  every picture/.style={font=\sffamily\footnotesize, line cap=round},
  >={Latex[length=1.6mm,width=1.3mm]},
  panel/.style={draw=none, fill=bgA, rounded corners=3pt},
  hbm/.style={draw=hbmD, fill=hbmF, rounded corners=1.5pt, line width=0.6pt},
  ddr/.style={draw=ddrD, fill=ddrF, rounded corners=1.5pt, line width=0.6pt},
  cmp/.style={draw=cmpD, fill=cmpF, rounded corners=1.5pt, line width=0.6pt},
  ctl/.style={draw=ctlD, fill=ctlF, rounded corners=2pt, line width=0.6pt},
  bad/.style={draw=badD, fill=badF, rounded corners=1.5pt, line width=0.6pt},
  plain/.style={draw=black!70, fill=white, rounded corners=1.5pt, line width=0.6pt},
  planned/.style={draw=black!45, dashed, fill=white, rounded corners=1.5pt},
  cell/.style={draw=black!55, line width=0.4pt, minimum width=3.2mm,
               minimum height=3.2mm, inner sep=0pt},
  h2d/.style={->, draw=h2dC, line width=0.9pt},
  d2h/.style={->, draw=d2hC, line width=0.9pt, densely dashed},
  flow/.style={->, draw=black!75, line width=0.6pt},
  hd/.style={font=\sffamily\footnotesize\bfseries},
  sub/.style={font=\sffamily\scriptsize, text=inkS},
  lane/.style={draw=black!40, fill=black!6, minimum height=4.6mm,
               minimum width=9mm, inner sep=1pt, font=\sffamily\scriptsize\bfseries},
}

\DeclareRobustCommand{\stepn}[1]{\tikz[baseline=(sn.base)]\node[circle, fill=black,
  text=white, inner sep=0.5pt, minimum size=3.3mm,
  font=\sffamily\bfseries\scriptsize](sn){#1};}

\newif\ifdraft\draftfalse
\ifdraft
  \newcommand{\gap}[1]{\textcolor{red}{[\textbf{Impl.\ gap:} #1]}}
  \newcommand{\planned}[1]{\textcolor{red}{[\textbf{Not implemented:} #1]}}
  \newcommand{\torun}[1]{\textcolor{red}{[\textbf{To run:} #1]}}
\else
  \newcommand{\gap}[1]{\GenericError{}{UNRESOLVED IMPLEMENTATION GAP}{}{}}
  \newcommand{\planned}[1]{\GenericError{}{UNRESOLVED PLANNED DESIGN}{}{}}
  \newcommand{\torun}[1]{\GenericError{}{UNRESOLVED MEASUREMENT}{}{}}
\fi

\newcommand{\btok}{b_{\mathrm{tok}}}
\newcommand{\rstar}{r^{\star}}
\newcommand{\rmin}{r_{\min}}
\newcommand{\Xlink}{X}
\newcommand{\Mkv}{M_{\mathrm{kv}}}
\newcommand{\BWkv}{\mathit{BW}_{\mathrm{kv}}}
\newcommand{\BWw}{\mathit{BW}_{\mathrm{w}}}
\newcommand{\sysname}{HeteroKV}

\SetKwComment{tcp}{\textcolor{blue!70!black}{\texttt{/* }}}{\textcolor{blue!70!black}{\texttt{ */}}}
\newcommand{\cmt}[1]{\tcp*[r]{\textcolor{blue!70!black}{\texttt{#1}}}}
\SetCommentSty{relax}
\SetKwProg{Proc}{Procedure}{:}{}
\SetKwInOut{Input}{Input}
\SetKwInOut{Output}{Output}
\SetAlFnt{\small}

\title{\textbf{HeteroKV: Request-Level KV Tiering Across Heterogeneous Memory for LLM Decode}}
\author{%
  Ben Ben-Ishay\textsuperscript{1,2} \qquad
  Leonid Yavits\textsuperscript{1} \qquad
  Zuher Jahshan\textsuperscript{1,2}\\[0.5em]
  {\normalsize \textsuperscript{1}Bar-Ilan University, Ramat Gan, Israel}\\
  {\normalsize \textsuperscript{2}Toga Networks, Israel}\\[0.25em]
  {\small \href{mailto:ben.ben.ishay@biu.ac.il}{\texttt{ben.ben.ishay@biu.ac.il}}}%
}
\hypersetup{pdfauthor={Ben Ben-Ishay, Leonid Yavits, Zuher Jahshan}}
\date{}

\begin{document}
\maketitle
\begin{abstract}
The throughput of a disaggregated decode node is set by its batch size, and the
batch size by how much KV cache fits in the HBM that the model weights leave
free. For large models this is a handful of long-context requests, and most of
the GPU's compute sits idle. Memory beyond HBM is moving closer: coherent
CPU--GPU links such as NVLink-C2C reach hundreds of gigabytes at several
hundred GB/s, fast enough to deliver KV within a single decode step. A second memory
tier can serve decode in four ways: read the same batch over both tiers, read
every request's KV over the link, swap a share of every request's layers
through HBM, or split the batch by request. We show with one capacity model
that only the last two grow the batch, that both are bounded by the KV the
link can move within a step, and that they differ in what each moved byte
costs HBM. We present \sysname{}, which splits the batch \emph{by request}.
\emph{Residents} keep their KV in HBM; \emph{riders} keep theirs in the second
tier, occupy no HBM blocks, stream it layer by layer behind the batch's
compute, and write back only each step's new token. \sysname{} needs only the GPU's ordinary
asynchronous copies and the engine's existing attention kernel, so the same
engine runs over PCIe and over NVLink-C2C. The capacity model, from a one-time
profile and the measured step time, decides every step how many requests ride
and which ones. We implement \sysname{} in vLLM, decompose its overhead on an
A100, measure that copies into HBM slow decode in proportion to their traffic,
and validate the model against the measurements. Projected to a GH200 serving
Qwen2.5-72B at long context, riders raise decode throughput by 37\%, three
and a half times the gain per unit of link bandwidth that reading the same
requests faster could reach. Because a rider returns only its new token, riders keep
that gain when other traffic loads the link toward the host, where swapping
layers through HBM loses most of its own.
\end{abstract}
\ifdraft\linenumbers\fi

\section{Introduction}\label{sec:intro}

LLM inference has two phases with opposite profiles. Prefill processes the
whole prompt at once and is compute-bound. Decode emits one token per request
per step, and every step reads all of the model's weights and every running
request's KV cache. Decode therefore does few operations per byte and is
memory-bound~\cite{splitwise}, and even large batches leave most of the GPU's
compute unused~\cite{mindgap}. Production systems run the two phases on
separate nodes~\cite{distserve,splitwise,mooncake}. On a decode node, one
lever sets throughput: the batch size. The weights are read once per step
whether the step serves one request or fifty.

The batch size is set by how much KV fits in HBM. A decode step reads every
weight once, so the weights take their full share of HBM before any request
is admitted. For a large model little is left. Qwen2.5-72B in fp8 occupies
76\,GB of a 96\,GB GH200, which leaves about 16\,GB for KV: three requests at
16k tokens. At that batch the compute the GPU can use is bounded below 1\%
(\cref{fig:util}). A longer context shrinks the batch further, in proportion.

Memory outside the GPU has always been an order of magnitude larger than HBM,
but until recently it sat too far away to serve KV during decode. Over PCIe, the
link to host memory is an order of magnitude slower than HBM: the A100 we
measure moves 25\,GB/s from host to device, at which a single 16k-token
request of Qwen2.5-72B, 5\,GB of KV, takes longer to arrive than several decode
steps. Tightly coupled CPU--GPU platforms change this. On a GH200,
NVLink-C2C connects the GPU to 480\,GB of host memory at 900\,GB/s in total,
450\,GB/s in each direction, seven times a PCIe Gen5 link~\cite{gh200page};
Pie measured 419\,GB/s from host to device~\cite{pie}. At that rate the link
delivers gigabytes of KV within one decode step, and host memory becomes a
second KV tier rather than an overflow area. CXL memory expanders extend the
same opportunity, adding capacity behind PCIe-class links. What matters for
decode is not which memory forms the second tier but two numbers: its capacity
and the bandwidth of the link that reaches it.

Three lines of prior work use host memory to hold KV. The first moves
attention off the GPU. CPU attention
offload pays off only when the GPU is weak relative to the CPU: NEO gains up
to $7.5\times$ on a T4 but 14\% on an H100~\cite{neo}. Attention
disaggregation instead runs attention on separate memory-optimised
devices~\cite{lamina}, which is specialised hardware.

The second line swaps KV through a staging buffer in HBM.
FlexGen~\cite{flexgen} targets offline, latency-insensitive batches. Pie
keeps a share of every request's layers in host memory, sized online to what
the link can hide, and swaps them through HBM buffers ahead of
use~\cite{pie}. It grows the batch past HBM, but every request pays the link
every step, none is served purely from HBM, and every swapped layer is written
back after use.

The third line reads host memory directly from the attention kernel.
DirectKV keeps every request's KV in CPU memory and streams it into the
kernel's shared memory~\cite{directkv}. When HBM suffices, it is slower than
SGLang serving from HBM, and on PCIe it is a capacity extension bounded by
the link~\cite{directkv}.

Each of these systems sends a given byte of KV through one path, HBM or the
link, and none decides at runtime which requests should take which path. On a
fast link that decision is what sets throughput. The requests whose KV fits in
HBM are best served from it, untouched; the link's value is the requests it
can add \emph{beyond} them, without taking any HBM capacity.

We present \sysname{}, a decode engine that serves two classes of request in
the same forward pass (\cref{fig:tiers}c). \emph{Residents} keep their KV in
HBM and read it at HBM bandwidth. \emph{Riders} keep theirs in the second tier,
hold no HBM blocks, and stream it layer by layer into a small rotating window
ahead of use, behind the whole batch's compute. Weights and all compute stay
on the GPU. Riders cost the link bytes instead of HBM capacity, so the link
grows the batch beyond what HBM can hold, and every added request shares the
step's single read of the weights. The extra batch grows with the link and with
the share of HBM the weights take (\cref{fig:potential}).

\sysname{} is agnostic to both the kernel and the tier. A rider's KV reaches
HBM through the GPU's ordinary asynchronous copies, one per layer, and is
attended by the engine's unmodified attention kernel. No kernel is written or
changed, and no architecture-specific hardware is needed: any memory that the
GPU's copies can reach at a known bandwidth can serve as the second tier, and
the capacity model needs only that bandwidth. The same engine runs over the
A100's PCIe link that we measure and over a GH200's NVLink-C2C. The
direct-access systems, by contrast, build the access path into their own
kernels: DirectKV into memory-aware CUDA kernels~\cite{directkv}, DAK into
kernels that repurpose the Tensor Memory Accelerator, a hardware engine
introduced with Hopper~\cite{dak}.

Pie~\cite{pie} also grows the batch past HBM over the link, by swapping a share
of every request's layers through HBM buffers, and it is bounded by the same
per-step link budget. A swapped layer is written back after use, so each byte
Pie moves crosses HBM twice and returns in the link's slower direction; a
rider's KV crosses HBM once, only its new token returns, and residents never
touch the link. Pie finds its share by probing, adding layers until compute
waits on the swap and then backing off, because it judges the optimal swap
schedule too complex to search~\cite{pie}; riders' budget is computed every
step from the measured step time. Pie also adds a swap kernel of its own and
a control loop to each model it supports~\cite{pie}; riders need neither.

Riders are not free, and how many pay off depends on the model, the node and
the step time. To our knowledge, \sysname{} is the first serving system that
decides online, every step, how many and which requests ride, from a capacity
model of a measured step time and the link bytes the step can hide. This paper
makes four contributions.
\begin{itemize}\itemsep1pt
\item \textbf{Request-level KV tiering} (\S\ref{sec:mm}). Each request is
  served from exactly one tier, both tiers run in one forward pass, and no
  rider KV is written back. It is built from two blocks, a rolling layer cache
  with a deferred write-back and step-invariant addressing, and it uses the
  engine's unmodified attention kernel.
\item \textbf{A capacity model and online admission} (\S\ref{sec:model},
  \S\ref{sec:admission}). A one-time profile and a measured step time decide
  whether riders pay and how many link bytes they may use; admission fills
  that budget every step. The same model ranks the four ways of using a
  second tier and shows which of them can grow the batch.
\item \textbf{The cost of copying into HBM} (\S\ref{sec:ablation}). Copies into
  HBM slow the decode GEMMs in proportion to their traffic, about four times
  more per byte over PCIe than for bulk copies. This term prices every design
  that stages KV through HBM, and it is what separates riders from layer swap.
\item \textbf{An implementation in vLLM and its evaluation}
  (\S\ref{sec:impl}--\S\ref{sec:analysis}). An ablation decomposes the cost of
  a second tier, A100 measurements validate the model, and the model projects
  GH200 beside the other ways of using a second tier.
\end{itemize}

\section{Background and Motivation}\label{sec:background}

\subsection{The Decode Node Is Bound by HBM Capacity}

A transformer layer's attention compares each new token's query with the keys
of every earlier token and mixes their values. Serving engines keep those keys
and values, the KV cache, so that a decode step computes them only for the new
token. A model with $L$ layers, $h_{\mathrm{kv}}$ KV heads of dimension $d$
and $s$ bytes per element stores $\btok = 2L\,h_{\mathrm{kv}}\,d\,s$ bytes per
token: 320\,KiB for Qwen2.5-72B with 16-bit KV. A decode step over a batch of
requests with contexts $S_i$ reads the weights $W$ once and
$\sum_i S_i\btok$ bytes of KV. The weights are shared by the batch; the KV is
not.

Prefill and decode stress different resources, so production systems place
them on separate nodes and hand each request's KV from one to the
other~\cite{distserve,splitwise,mooncake}. This paper is about the decode
node. Its KV arrives over the network once per request, and where it lands,
HBM or host memory, is the decode node's choice.

\begin{figure}[t]
\centering
\includegraphics[trim=0.00bp 0.00bp 1.23bp 1.26bp]{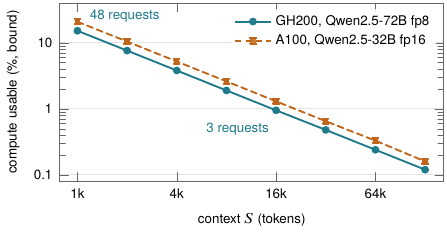}
\caption{\textbf{Decode leaves compute idle, and more so as context grows.}
Roofline bound on the share of the GPU's compute a decode step can use at the
largest batch that fits in the HBM left after the weights. Analytic.}
\label{fig:util}
\end{figure}

On that node, because the weights are read once per step, the work per byte read grows with
the batch, and so does the share of the GPU's compute a step can use. The
batch, in turn, is what fits in the HBM the weights leave free: at most
$\Mkv/(S\btok)$ requests of context $S$. \Cref{fig:util} combines the two into
a roofline bound. For Qwen2.5-72B in fp8 on a GH200, a full batch at 1k tokens
can use at most 15\% of the GPU's compute; at 16k tokens it is three requests
and under 1\%. The bound falls as $1/S$. Measurements of large-batch decode
agree that compute, not memory, is what goes unused~\cite{mindgap}.

\subsection{A Second Memory Tier}

The second tier is reached over a link: PCIe on most servers, NVLink-C2C on a
GH200 (450\,GB/s per direction~\cite{gh200page,directkv}, 419\,GB/s measured
from host to device~\cite{pie}), and a PCIe-class link to a CXL memory
expander. Whatever the tier, the bandwidth available to a GPU is that of the
slower of the GPU's own host link and the tier's link; we call it $\Xlink$.

\begin{figure*}[t]
\centering
\includegraphics[trim=0.00bp 0.00bp 0.01bp 0.00bp]{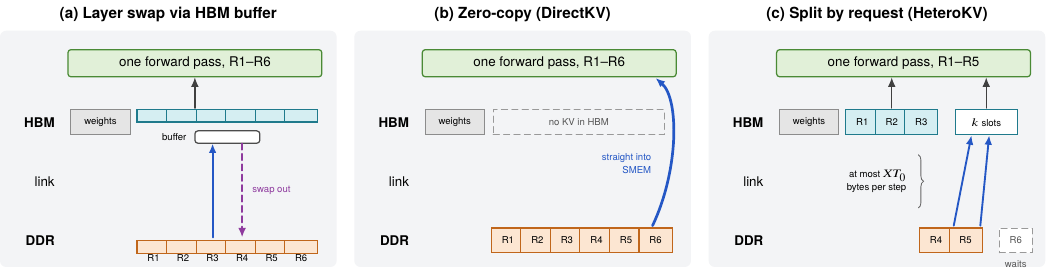}
\caption{\textbf{One path per byte, or both.} (a) Layer swapping~\cite{pie} keeps a
share of every request's layers, sized online, in host memory and swaps them through an HBM buffer, in
and back out. (b) DirectKV keeps all KV in host memory and streams it into the
kernel's shared memory; HBM holds no KV. (c) \sysname{} splits the batch by
request: residents (R1--R3) read HBM, riders (R4, R5) stream from DDR into a
$k$-slot window within the link's per-step budget, and both run in one forward
pass. R6 waits.}
\label{fig:tiers}
\end{figure*}

Existing systems that use host memory for KV send each byte through one path
(\cref{fig:tiers}). Layer swapping keeps a share of every request's layers in
host memory, sized online to what the link can hide, and swaps them through
an HBM buffer~\cite{pie}. Every request crosses the link every step, and each layer is
swapped back out after use. DirectKV keeps all KV in host memory and streams it into the
attention kernel's shared memory~\cite{directkv}. Its HBM holds weights and
no KV. In both, a byte of KV is read either at HBM bandwidth or at link
bandwidth; the two are never used for different requests in the same step.

\begin{figure}[t]
\centering
\includegraphics[trim=0.00bp 0.00bp 0.00bp 3.43bp]{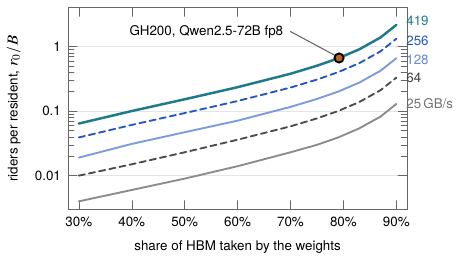}
\caption{\textbf{What the link could add.} Requests the link can carry per step
relative to those HBM holds, $r_0/B = T_0\Xlink/\Mkv$, for a GPU with
96\,GB of HBM at 4\,TB/s, one curve per link bandwidth $\Xlink$ (GB/s; 25 and
419 are measured rates). An upper bound, before the costs $F$ and $c$ of
\S\ref{sec:model}.}
\label{fig:potential}
\end{figure}

\Cref{fig:tiers}c is the alternative this paper builds. The batch is split by
request. Residents fill HBM as before. Riders keep their KV in host memory and
stream it in one layer ahead, as many as the link can carry within a step:
$\Xlink T_0$ bytes, for a step time $T_0$. For a workload of one context $S$,
HBM holds $B = \Mkv/(S\btok)$ residents and the link carries
$r_0 = T_0\Xlink/(S\btok)$ riders, so riders add
$r_0/B = T_0\Xlink/\Mkv$ to the batch. \Cref{fig:potential} plots that
ratio. It is large only when the link is fast and the weights take most of
HBM, since both lengthen $T_0$ and shrink $\Mkv$. On a GH200 serving
Qwen2.5-72B in fp8, the link could carry two thirds as many requests again as
HBM holds. This is an upper bound: it ignores what a rider costs.

\subsection{When Riders Pay}

\begin{figure}[t]
\centering
\includegraphics[trim=0.00bp 4.15bp 0.00bp 32.88bp]{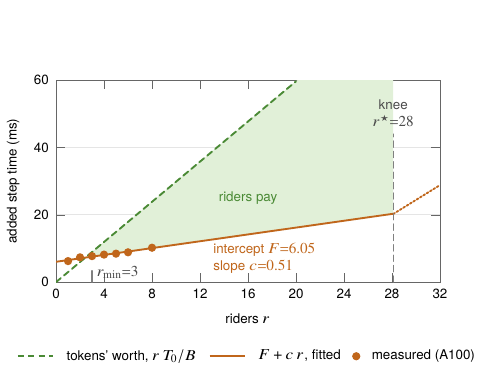}
\caption{\textbf{When riders pay}, on one A100 run (Qwen2.5-32B, 16
residents, $T_0 = 47.7$\,ms). Each rider adds $c$ and the first adds $F$; each
is worth $T_0/B$ of step time. Riders pay in the shaded region, from
$\rmin$ to the knee, where their transfer stops hiding behind the step; the dotted line past the knee is the model,
not a measurement.}
\label{fig:worth}
\end{figure}

A rider joins the batch as one more row of every matrix multiply; only its
attention reads a different place. It is not free. The first rider adds a
fixed cost $F$ to the step, and each rider adds a further cost $c$. A batch of
$B$ residents produces $B$ tokens per step, so one token is worth $T_0/B$ of
step time, and riders pay when they add more tokens than step time:
$r\,(T_0/B - c) > F$. Two conditions follow. A rider must cost less than a
token is worth, $c < T_0/B$. And there must be enough riders to repay $F$.
Riders can be added only while their KV crosses the link within one step;
beyond that point, the \emph{knee}, each rider's transfer adds to the step.

\Cref{fig:worth} shows the three on one measured A100 run. Below the dashed
line, the riders' tokens are worth more than the time they add; three riders
are enough to repay $F$ here, and the knee lies far to the right.
\S\ref{sec:model} turns these conditions into a model, and
\S\ref{sec:ablation} measures what $F$ and $c$ are made of.

\section{The Capacity Model}\label{sec:model}

The capacity model decides, for one model on one node, whether riders pay, how
many of them pay, and how many bytes they may move per step. It is built from a
profile taken once per model and node, plus one quantity, the baseline step
time $T_0$, that is measured on the serving node itself. Admission
(\S\ref{sec:admission}) then executes its decision every step.

\begin{table}[htb]
\centering\small\setlength{\tabcolsep}{3.5pt}
\caption{\textbf{The capacity model's inputs.} The first group describes the
model and the node; the second is the feature's profile (\S\ref{sec:profile}).}
\label{tab:symbols}
\begin{tabular}{@{}l >{\raggedright\arraybackslash}p{3.9cm} >{\raggedright\arraybackslash}p{2.2cm}@{}}
\toprule
Symbol & Meaning & Obtained by \\
\midrule
$L$, $\btok$ & layers; KV bytes per token, $2L\,h_{\mathrm{kv}}\,d\,s$ & model config \\
$\Mkv$ & HBM left for KV after weights and activations & engine's memory profile \\
$B$ & residents that fit: $\sum_{\mathrm{res}} S_i\btok \le \Mkv$ & from $\Mkv$ \\
$T_0$ & step time with $B$ residents, no riders & measured on the node \\
$\Xlink$ & host-to-device bandwidth the copy stream achieves & copy benchmark \\
\midrule
$F$ & fixed cost per step once any rider exists & profile fit \\
$c$ & exposed cost of each additional rider & profile fit \\
\bottomrule
\end{tabular}
\end{table}

\subsection{Profiling the Overhead: $F$ and $c$}\label{sec:profile}

Riders slow the step. The profile measures by how much, as a function of the
rider count $r$. It holds a full resident cohort fixed, adds riders one at a
time, and records the step time $T(r)$ over decode-only steps; the overhead is
$\Delta T(r) = T(r) - T_0$. Below the knee defined in \S\ref{sec:pays}, the
overhead is affine:
\begin{equation}
  \Delta T(r) \;=\; F + c\,r .
  \label{eq:law}
\end{equation}
The two coefficients are different kinds of work. $F$ is paid once per step as
soon as one rider exists, independent of how many: per layer, the second
attention call over the rider rows and the write of the new token's $K,V$ to the
host copy (\S\ref{sec:mm}). $c$ is what each rider adds that cannot overlap
with compute. It has four parts. The \emph{mechanism} part, $c_{\mathrm{m}}$, is
the rider's per-layer copy launches and its rows in that attention call; it
depends neither on context nor on link speed. The second part is the rider's
attention itself, which reads its $S$ keys and values from the device slot, the
same HBM read a resident's attention performs. The third is the price of
landing those bytes in HBM. Below the knee the transfer's \emph{time} hides
behind the previous layer, but its \emph{bytes} are written into HBM while the
step runs, and a decode step is bound by HBM bandwidth: every byte the copy
writes is bandwidth the step's own reads lose. The fourth is the one part of
the transfer that cannot hide: the first layer has no previous layer to hide
behind, so $1/L$ of the rider's bytes cross the link in the open. So
\begin{equation}
\begin{aligned}
  c(S) &\;=\; c_{\mathrm{m}} + \frac{S\btok}{\BWkv} + \kappa\,\frac{S\btok}{\mathit{BW}}
           + \frac{S\btok}{L\,\Xlink},\\
  T_0 &\;=\; \frac{W}{\BWw} + \sum_{\mathrm{res}} \frac{S_i\btok}{\BWkv},
\end{aligned}
  \label{eq:cS}
\end{equation}
where $\BWw$ and $\BWkv$ are the HBM bandwidths that weight and KV reads
achieve, $\mathit{BW}$ is the HBM peak, and $\kappa$ is the step time lost per
unit of HBM time the copy's writes occupy. The baseline step pays the
attention term for each resident. The contention term does not depend on the
link's speed: a faster link writes the same bytes in less time, at a
proportionally higher rate. We measure $\kappa = 1.06$ on A100 for bulk copies
(\S\ref{sec:ablation}). DAK observes the same on GH200: background copies
degrade local memory performance by up to 10\%, and the degradation scales
with the ratio of link to HBM bandwidth~\cite{dak}, which is what the term
expresses.

Three rules make the fit trustworthy. First, only points well below the knee are
kept, those whose transfer time is at most a tenth of $T_0$. A run that crosses
the knee adds exposed transfer at high $r$, which steepens the line and lowers
its intercept, overstating $c$ and understating $F$ together. Second, the profile
is repeated at several depths, and both coefficients are expressed per layer,
$F = f_L L$ and $c = c_0 + c_L L$, so one profile carries to a model of
different depth. Third, it is repeated at several contexts with the
transfer's bytes removed, which separates $c_{\mathrm{m}}$ from the attention
term of \cref{eq:cS}; $F$ does not depend on context. A single run past the knee gives the third coefficient: there the step is
the link time plus $\delta$ (\cref{eq:step}), so $\delta$ is read off as their
difference. The contention
coefficient $\kappa$ is measured directly: the
step's weight GEMMs are timed while a second stream copies into HBM at a
controlled rate (\S\ref{sec:ablation}).

\subsection{When Riders Pay}\label{sec:pays}

With $B$ residents, a step delivers $B$ tokens in $T_0$, so one token is worth
$T_0/B$ of step time. Adding $r$ riders multiplies the tokens per step by
$1+r/B$ and the step time by $1+(F+c\,r)/T_0$. The throughput gain is
\begin{equation}
  G(r) \;=\; \frac{1 + r/B}{1 + (F + c\,r)/T_0},
  \label{eq:gain}
\end{equation}
which exceeds one exactly when
\begin{equation}
  r\left(\frac{T_0}{B}-c\right) \;>\; F .
  \label{eq:pays}
\end{equation}
Three conditions follow, each of a different kind.
\begin{itemize}\itemsep1pt
\item \textbf{The gate}, $c < T_0/B$. If one rider costs more step time than
  one token is worth, no number of riders pays. The gate depends on neither $r$
  nor $F$, and it is a property of the implementation: the building blocks of
  \S\ref{sec:mm} exist to pass it.
\item \textbf{Break-even}, $r \ge \rmin$. Riders must be numerous enough to
  repay $F$. The smallest such count is
  $\rmin = \lfloor F/(T_0/B - c)\rfloor + 1$.
\item \textbf{The knee}, where the link stops hiding. With $\Xlink$ the
  host-to-device bandwidth the copy stream achieves, the riders' transfer
  takes $\sum_i S_i\btok/\Xlink$. It hides behind the step, and the step is
  not $T_0$: every admitted rider lengthens it, by $F$ for the first and $c$
  for each, so each rider widens the window the next one's transfer hides in.
  Not all of the step is window. A part of it, $\delta$, has no copy in
  flight, and the profile measures it alongside $F$ and $c$
  (\S\ref{sec:profile}). The riders hide while
  $\sum_i S_i\btok/\Xlink \le T_0 + F + c\,r - \delta$; past that point the
  link sets the step, so
  \begin{equation}
    T(r) \;=\; \max\Bigl(T_0 + F + c\,r,\;\; \sum_i \frac{S_i\btok}{\Xlink} + \delta\Bigr).
    \label{eq:step}
  \end{equation}
  For riders of equal context $S$ the knee is
  $\rstar = (T_0 + F - \delta)/(S\btok/\Xlink - c)$.
\end{itemize}
The throughput gain of \cref{eq:gain} is the general
$G(r) = (1+r/B)\,T_0/T(r)$ below the knee. When the gate holds, $G$ increases
with $r$ up to the knee (its derivative has the sign of $T_0 + F - cB$, which
the gate makes positive). Past the knee every rider adds its whole transfer and
one token, and $G$ falls as long as $\delta < B\,S\btok/\Xlink$, which holds
at every point we evaluate. The best count is therefore one of the two whole
numbers around the knee: the last rider that hides, or the first whose
transfer is partly exposed but still adds more than it costs. The decision is
\begin{equation}
  r \;=\;
  \begin{cases}
    \arg\max_{\,r \in \{\lfloor\rstar\rfloor,\, \lceil\rstar\rceil\}} G(r)
      & \text{if } c < T_0/B \text{ and } r \ge \rmin,\\
    0 & \text{otherwise.}
  \end{cases}
  \label{eq:decision}
\end{equation}
With mixed contexts there is no single count; admission applies the same test
one request at a time, adding a rider while \cref{eq:step} predicts that it
raises throughput (\S\ref{sec:admission}).

\subsection{What Context Does and Does Not Change}\label{sec:context}

For a workload of one context $S$, both tiers fill in proportion to $1/S$: HBM
holds $B = \Mkv/(S\btok)$ residents, and within the residents' step the link
moves the KV of $r_0 = T_0\Xlink/(S\btok)$ riders. Their ratio,
\begin{equation}
  \frac{r_0}{B} \;=\; \frac{T_0\,\Xlink}{\Mkv},
  \label{eq:ratio}
\end{equation}
is, to first order, the throughput riders add, and it does not depend on $S$;
riders' own step time and the tail $\delta$ move the knee of \cref{eq:step}
around $r_0$. Nor does $T_0$ of a
full cohort: it reads the weights and $\Mkv$ bytes of KV whatever the context.
A longer context
fits fewer residents \emph{and} fewer riders, and leaves the ratio unchanged:
what riders can add is set by the hardware, by how many bytes the link moves
in one step relative to how many bytes of KV HBM holds. What riders \emph{cost}
does depend on context, mildly and favourably: $r_0$ riders read
$r_0 S\btok = T_0\Xlink$ bytes of attention, and write as many into HBM,
whatever $S$ is, while their mechanism cost $r_0 c_{\mathrm{m}}$ falls as
$1/S$. Context also matters
in two places. When choosing a workload, the rider count is an integer
(\S\ref{sec:opoint}). When admitting from a queue of mixed contexts, it decides
\emph{which} requests should ride (\S\ref{sec:admission}).

\subsection{Applying the Model: the Operating Point}\label{sec:opoint}

To run a model on a node, the system first serves the largest resident cohort
that fits, with no riders, and measures its step time; that is $T_0$. With
$\Xlink$ and the profile, \cref{eq:gain,eq:decision} then give the gain at any
context, and admission re-applies them every step against a $T_0$ it keeps
measuring (\S\ref{sec:admission}).

\begin{figure}[t]
\centering
\includegraphics[trim=0.00bp 0.00bp 5.00bp 0.00bp]{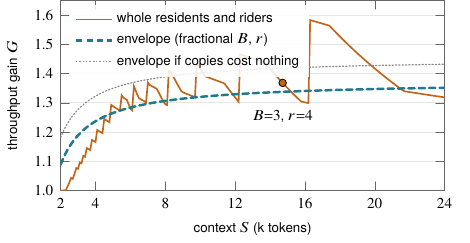}
\caption{\textbf{Gain against context} for Qwen2.5-72B (fp8 weights) on a
GH200, from the capacity model with $c$ and $T_0$ as functions of context
(\cref{eq:cS}), including the bandwidth the riders' copies take from HBM, and
riders admitted while they still raise throughput (\cref{eq:decision}).
Residents and riders are whole requests, so the gain jumps up and down around
a slowly rising envelope, falling at every context where one fewer rider or
resident fits; the dotted line is the envelope if the copies cost HBM
nothing. Projection, not measurement.}
\label{fig:gain-ctx}
\end{figure}

Because residents and riders are whole requests, the gain does not vary
smoothly with context (\cref{fig:gain-ctx}). $B$ drops by a whole resident at
each context where one fewer fits, and the gain jumps with it. Riders change
more gently. As the context grows, the knee falls as $1/S$ and the last
rider's transfer is exposed a little more; the rider is kept while it still
pays, so a small rise in context or in measured step time costs a fraction of
a rider's worth, not a whole rider.

For Qwen2.5-72B (fp8 weights, $L{=}80$) on a GH200 the envelope rises slowly,
from $1.31\times$ at 8k tokens to $1.35\times$ at 24k, because the riders'
mechanism cost falls with context (\S\ref{sec:context}). The isolated
peaks above it, up to $1.58\times$ at 16.3k, lie where HBM strands most of one
resident's KV, so the baseline is at its weakest; we report the envelope and
treat those peaks as placement, not gain. At context 14\,724, for example,
$B = 3$ residents fit and $T_0 = 31.0$\,ms, so a token is worth
$T_0/B = 10.3$\,ms. Each rider costs
$c = 3.93$\,ms: 1.88\,ms of its own attention, 1.28\,ms of HBM bandwidth taken
by its copy, 0.14\,ms for its exposed first layer, and 0.63\,ms of mechanism.
The gate holds by $2.6\times$ and break-even is $\rmin = 1$. The link moves
one rider's KV in 11.5\,ms, so with $\delta = 6.8$\,ms the knee is
$\rstar = 3.75$: three riders hide, and a fourth exposes 1.9\,ms of its
transfer but still adds a token for less than the step time per token. Four
riders give $1.37\times$ throughput, against $1.20\times$ if only the riders
that hide behind $T_0$ alone were admitted; the envelope at this context is
$1.34\times$. What binds is the knee, not the gate. If the copies cost
nothing, the same point would give $1.45\times$ (dotted in
\cref{fig:gain-ctx}); \S\ref{sec:eval-proj} gives the projection's
sensitivity to each input.

\paragraph{What the link's bandwidth is worth.} The link adds $\Xlink/\mathit{BW}
= 10.5\%$ to the GPU's memory bandwidth (419\,GB/s on 4\,TB/s). A useful
measure of how well a design spends it is the throughput gained per unit of
bandwidth added,
\begin{equation}
  \eta \;=\; \frac{G - 1}{\Xlink/\mathit{BW}} .
  \label{eq:eta}
\end{equation}
Using the link only to read the \emph{same} requests' KV faster is bounded by
$\eta \le 1$: a step bound by memory bandwidth shortens by at most
$(\mathit{BW}+\Xlink)/\mathit{BW}$, before any contention. That is the regime
of bandwidth aggregation: DAK splits each operation's bytes between the tiers
and defines the bandwidth available as that of HBM plus the link~\cite{dak}.
DirectKV reads all KV over the link, and its efficiency is, in its own words,
``fundamentally limited by the bandwidth of the CPU--GPU
interconnect''~\cite{directkv}; when HBM suffices, the all-HBM engine is
faster~\cite{directkv}. A design that uses the link to add \emph{requests} can
exceed the bound, and riders do so.
Riders spend the link on \emph{more requests}, each of
which shares the weight read the batch already pays for; a rider's cost is its
own attention and its bytes, never a share of $W$. At the example above
$\eta = 3.5$, after paying the contention, and the envelope gives
$\eta = 2.9$--$3.4$ across 8k--24k tokens. The ratio of
\cref{eq:ratio} is largest where HBM is scarcest relative to the link, with
heavy weights and few residents. That is the regime the design exists for.
On a GH200, $T_0$ would be measured, not computed. Here it comes from
\cref{eq:cS} with the bandwidth efficiencies measured on A100; the projection's
sensitivity to it, and to every other input, is in \S\ref{sec:eval-proj}.

\section{Design}\label{sec:design}

\begin{figure*}[t]
\centering
\includegraphics[trim=5.68bp 6.63bp 6.63bp 6.63bp]{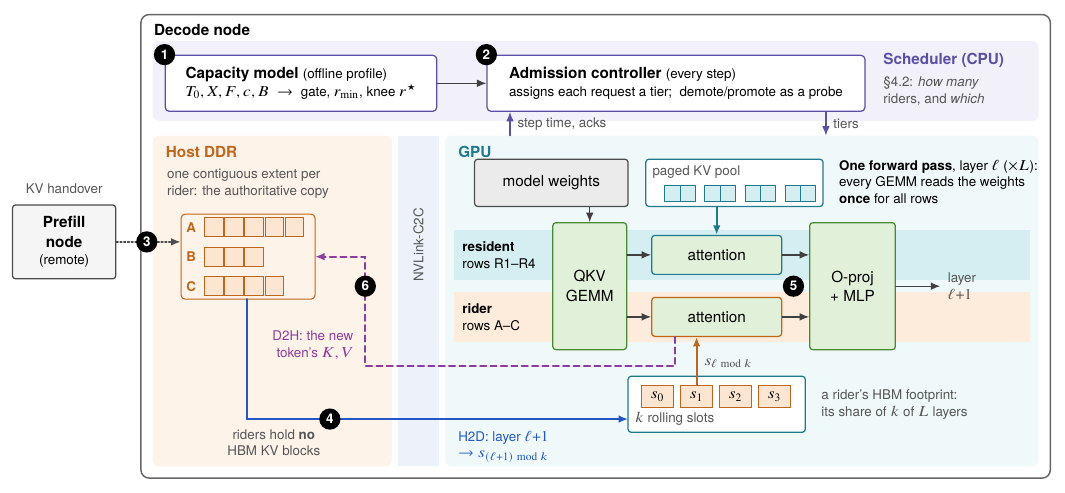}
\caption{\textbf{System overview on one decode node.}
\stepn{1}~The capacity model turns an offline profile into the limits admission
must respect, and \stepn{2}~the admission controller assigns each request a tier
every step. Residents keep their KV in the paged HBM pool; a rider's KV arrives
from prefill into host DDR \stepn{3}, and the rider holds no HBM blocks. Both are
rows of \emph{one} forward pass: \stepn{4}~each layer's rider KV is streamed into
a rotating slot while the previous layer computes, \stepn{5}~attention reads the
two KV sources while every other operator runs once over the whole batch, and
\stepn{6}~the new token's $K,V$ is written back to the authoritative host copy.}
\label{fig:overview}
\end{figure*}

A decode node serves two kinds of request at once (\cref{fig:overview}). A
\emph{resident} keeps its whole KV cache in the paged HBM pool, exactly as in an
unmodified engine. A \emph{rider} keeps its KV cache in host DDR, holds no blocks
of the HBM pool, and is decoded \emph{in the same forward pass} as the residents:
it is one more row of every GEMM, and only attention reads its KV from a
different place. Riders are therefore \emph{additive} to the residents rather
than substitutes for them. That is the distinction from every system that tiers
KV at request granularity by taking turns, where a request whose KV is in host
memory is not executing~\cite{vllm,sglang}.

\paragraph{What a rider costs.} With context $S$, $\btok$ bytes of KV per token,
$L$ layers and a rolling window of $k$ layer-slots, a resident occupies $S\btok$
of HBM for as long as it runs. A rider occupies only its share of the window,
$\tfrac{k}{L}S\btok$, but moves $S\btok$ across the CPU--GPU link \emph{every
step}, since generating each token reads its whole history. A rider therefore
trades HBM capacity for link time, byte for byte. Both are budgets measured in
bytes: HBM capacity bounds the residents, and the bytes the link can move within
one step bound the riders. The scarce resource on the rider side is that link
time per step, and it is what the capacity model (\S\ref{sec:model}) and
admission (\S\ref{sec:admission}) budget.

\paragraph{The three components.} \stepn{1}~The \emph{capacity model}
(\S\ref{sec:model}) turns a profile of the node and a measured baseline step time
into a decision: whether riders pay, and how many bytes they may move per step.
\stepn{2}~The \emph{admission controller} (\S\ref{sec:admission}) executes that
decision every step, assigning each request a tier.
\stepn{3}--\stepn{6}~The \emph{heterogeneous KV memory manager} (\S\ref{sec:mm})
executes the step. It receives a rider's KV into host DDR, streams each layer of
it into a rotating device slot ahead of use, and lets attention read two KV
sources while every other operator runs once over the whole batch. It then
writes each new token back to the authoritative host copy, off the critical path.

\paragraph{The design principle.} Each building block below removes one cost
that would otherwise grow with the context or with the bytes moved. Together they
leave a rider costing only the work that cannot be overlapped: a per-rider
mechanism cost $c_{\mathrm{m}}$ that is independent of context and of link
speed, the rider's own attention, which any request pays, and a fixed per-step
cost $F$ (\S\ref{sec:profile}). The link then buys one thing only, the number of
riders whose transfer it can hide in a step, which is the quantity admission is
built around.

\subsection{The Heterogeneous KV Memory Manager}\label{sec:mm}

The memory manager has two building blocks, and together they make a rider
cheap. What each is worth is measured in \S\ref{sec:ablation}.

\subsubsection{A Rolling Layer Cache}\label{sec:rolling}

\begin{figure*}[t]
\centering
\includegraphics[trim=0.00bp 4.84bp 0.00bp 0.00bp]{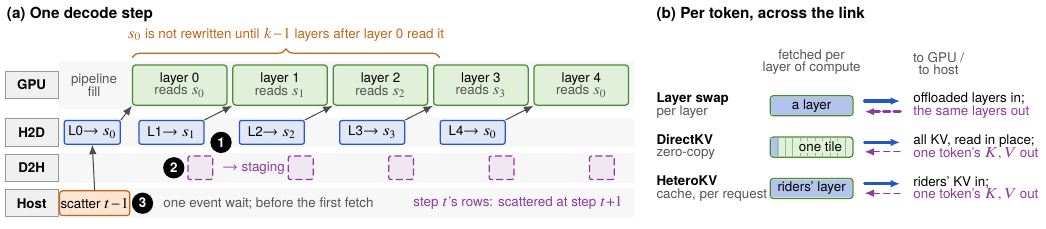}
\caption{\textbf{The rolling layer cache.}
(a)~\stepn{1}~While layer $\ell$ computes, the rider KV of layer $\ell{+}1$ streams
into slot $s_{(\ell+1)\bmod k}$; each layer waits only on its own slot's event, and
a slot is not rewritten until $k{-}1$ layers after it was read. Because the host
copy stays authoritative, a slot is a cache line, not a swap buffer: the only
traffic back is the new token. \stepn{2}~Each layer's new $K,V$ is copied without
blocking into pinned staging; nothing waits for it. \stepn{3}~The write into the
host copy is \emph{deferred}: at the start of the next step the host waits on one
event, already satisfied, and scatters every staged layer at once, before that
step's first fetch reads the host copy.
(b)~Layer swapping~\cite{pie} streams a layer of every request and writes the same layer back;
zero-copy attention (DirectKV) streams all KV a tile at a time inside the kernel;
\sysname{} streams only the riders' layer, behind a whole layer of compute, and
writes back one token. The effect of each mechanism is measured in
\S\ref{sec:ablation}.}
\label{fig:rolling}
\end{figure*}

\paragraph{Challenge.} A rider's KV must be on the device when its layer's
attention runs, but holding it there for the whole step would forfeit the
capacity the rider exists to free. The transfer must also stay off the critical
path. Decode attention has an arithmetic intensity of only the GQA group size,
so there is almost no arithmetic \emph{inside} attention to hide a host fetch
behind.

\paragraph{Design.} The device holds $k$ layer-slots, shared by all $L$ layers
and by every rider; layer $\ell$ reads slot $s_{\ell \bmod k}$
(\cref{fig:rolling}a). While layer $\ell$ computes, a copy stream issues the
riders' KV for layer $\ell{+}1$ into $s_{(\ell+1)\bmod k}$. Layer $\ell{+}1$
waits only on its own slot's event, and a slot is not overwritten until $k$
layers later. The fetch therefore hides behind a \emph{whole layer} of compute,
not behind one attention tile: QKV, attention, output projection and MLP, which
in decode are long, weight-bound GEMMs.

The window is a \emph{cache}, not a swap area. The host copy is authoritative:
each new token's $K,V$ is written to the current slot, so this step's attention
sees it, and to the host copy, so the slot can later be overwritten with nothing
to save. Link traffic is therefore one-way in bulk: a rider's history comes in
once per step, and only one token's $K,V$ per layer goes out.

\paragraph{Deferring the write-back.} Writing that token back must not stall the
step. A per-layer device-to-host copy that the compute stream waits on is a
synchronisation point in every layer, whatever its size: the GPU idles until a
few kilobytes have crossed the link. We split the write in two
(\cref{fig:rolling}a, \stepn{2} and \stepn{3}). During the step, each layer's new $K,V$ is
copied \emph{without blocking} into pinned host staging, and compute proceeds
at once; nothing waits on the copy during the step. The scatter from staging into the riders'
authoritative host extents is \emph{deferred to the start of the next step},
behind a single event wait. By then the copies have long finished, so the wait
has already elapsed. Correctness rests on ordering, not on a guard. The scatter
runs first in the next step's setup, before any copy of that step reads the host
copy, and no prefetch crosses a step boundary. The next step's fetch therefore
always carries the new token. The $2L$ blocking copies per step ($K$ and $V$ per
layer) become $2L$ asynchronous ones and one wait.

\paragraph{Why not swap, or zero-copy.} Both of the closest systems apply one
mechanism to \emph{every} request alike. Layer swapping~\cite{pie} stages KV
through device buffers with per-layer prefetch and sizes the share of layers it
offloads to what the link can hide, so it too grows the batch, under the same
per-step ceiling as riders. But its unit is the layer, applied to every
request, and its buffers hold the authoritative KV: it swaps the coldest layer
back out once it has been computed~\cite{pie}. Each offloaded byte therefore
crosses the link twice per token, the second time in the slower direction
(371 against 419\,GB/s on GH200~\cite{pie}), and is written into HBM and read
back out of it (\cref{fig:rolling}b). DirectKV~\cite{directkv} keeps the KV cache in CPU memory
and has the attention kernel stream it from host memory straight into the SMs'
shared memory. Every byte of every request's KV therefore crosses the link every
step, so decode attention runs at link bandwidth while HBM bandwidth goes unused
for KV. And the overlap lives inside the attention kernel, so a fetch can hide
only behind that kernel's own tiles. Concurrently, DAK~\cite{dak} also splits
the batch by request, but with a fixed ratio given in advance, for offline
batches, inside a custom Hopper TMA kernel, and with no runtime decision about
how many or which requests leave HBM.
\sysname{} splits the batch instead. Residents
read their KV from HBM at HBM bandwidth. Only the riders that admission selects
use the link, each byte once, and their fetch hides behind a whole layer of
every row's compute. The two bandwidths add up rather than one replacing the
other. The tier interface keeps a zero-copy kernel substitutable for the
rider path.

\subsubsection{Step-Invariant Addressing}\label{sec:addressing}

\begin{figure}[t]
\centering
\includegraphics[trim=3.41bp 5.68bp 5.68bp 0.00bp]{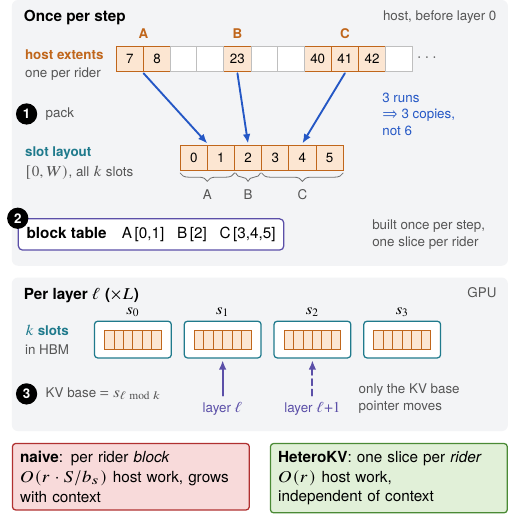}
\caption{\textbf{Step-invariant addressing: addresses are fixed per step, contents
change per layer.} \stepn{1}~Once per step the riders' blocks are packed, in order,
into one slot layout $[0,W)$ that every one of the $k$ slots shares; each
contiguous run of host blocks becomes one copy (block-major storage with $K$ and
$V$ split keeps a run contiguous). \stepn{2}~One block table, one slice per rider,
indexes that layout; it is built once per step and serves all $L$ layers.
\stepn{3}~Moving from layer $\ell$ to $\ell{+}1$ changes only the KV base pointer
handed to attention, to slot $s_{(\ell+1)\bmod k}$. Measured in
\S\ref{sec:ablation}.}
\label{fig:addressing}
\end{figure}

\paragraph{Challenge.} A paged engine stores KV in fixed-size \emph{blocks}
(pages) of $\mathit{bs}$ tokens each; vLLM's default is 16 tokens, so a request
of context $S$ occupies $\lceil S/\mathit{bs}\rceil$ blocks. Attention finds a
request's KV through a \emph{block table}: for each request, the list of block
indices at which its KV sits in one device tensor. A rider's KV is not in that tensor. It lives in a host extent and
is copied, layer by layer, into whichever slot is current. The obvious way to
address it is to translate every rider block into a slot block for every layer.
That costs host work proportional to the number of rider blocks,
$r \cdot S/\mathit{bs}$, on every layer of every step. It grows with exactly the
long contexts the design targets, and it sits on the critical path, because the
table must exist before attention runs.

\paragraph{Observation.} Across one step, only two things change. From layer to
layer, the slot changes but the riders do not. From step to step, the riders
change. If every slot of a step uses the \emph{same layout}, then one table
serves every layer of that step, and the only per-layer difference is which slot
the table points into.

\paragraph{Design.} Once per step, at the start, three things are computed
(\cref{fig:addressing}). \stepn{1}~\emph{Pack:} the active riders' host blocks
are laid out back to back in a dense \emph{slot layout} $[0,W)$, one rider after
another; every one of the $k$ slots uses this layout. \stepn{2}~\emph{One table:}
the block table for the rider rows is built once, against that layout, and each
rider's entry is a single slice, $[\mathit{start}, \mathit{start}+n_i)$. Building
it costs one operation per rider, not one per block. \stepn{3}~\emph{Per layer, a
pointer:} moving from layer $\ell$ to $\ell{+}1$ changes only the KV base pointer
handed to attention, from slot $s_{\ell \bmod k}$ to $s_{(\ell+1) \bmod k}$; the
table is reused unchanged. The same layout also fixes the copies. Host blocks
that are contiguous in the extent and land contiguously in the layout form one
\emph{run}, and each run is one DMA per layer. Host KV is stored block-major
with $K$ and $V$ in separate arrays, so a run is contiguous in host memory and
needs no host-side gather. The copy engine does the packing.

What remains is per-rider work that does not depend on context: one slice of
the table and one set of copies per rider. That is the property the capacity
model relies on: the mechanism part of $c$, $c_{\mathrm{m}}$, is independent of
$S$, and only the rider's attention grows with it (\cref{eq:cS}).

\paragraph{Attention over two sources.} Attention runs as two calls per layer.
The first covers every row against the paged pool, with each rider's sequence
length masked to a single key so that its rows do no wasted work. The second
gathers the rider rows, attends them against the slot, and scatters the
outputs back. The second call exists because the window is a separate tensor
and the kernel takes one KV pointer; a fused kernel would remove it.

\subsection{Admission}\label{sec:admission}

The admission controller carries out the capacity model's decision
(\cref{eq:decision}) every step. It keeps $T_0$ current, re-derives $\rmin$
from it, and assigns each request a tier, adding riders while the step-time
law of \cref{eq:step} predicts that each one raises throughput
(\cref{alg:admit}).

\paragraph{Which requests ride: the largest.} When more requests are waiting
than HBM can hold, the controller must decide which of them take HBM and which
take the link. Each request spends its bytes from exactly one budget: HBM
capacity as a resident, or link bytes per step as a rider. Whichever budget it
spends, it delivers one token per step. The tiers differ in what else they charge. A resident costs
nothing beyond its bytes, while every rider also costs $c$ of step time,
however long its context. A large rider spends that $c$ on many hidden bytes,
and a small one on few. Taking the largest candidates first therefore
moves the most bytes for the least added step time. It also leaves the smallest
requests for HBM, which is the larger budget and so holds the most of them. A
cohort of large riders is also a small one, so the controller still checks
$\rmin$. At our operating point $\rmin = 1$, so this check does not bind.

\paragraph{Keeping $T_0$ honest.} The prediction starts from $T_0$, and a step
that already carries riders is slower. Measuring $T_0$ on such steps would
count the riders' own cost as room for more riders, which would admit more
and slow the step further. $T_0$
is therefore an average over steps that carry no rider (line~\ref{alg:t0}).

\paragraph{Every migration is a hypothesis.} A move the model predicts to pay can
still be wrong for latency. On A100, a demotion
that passed the byte test raised inter-token latency from about 6 to 24\,ms. The
controller therefore moves running requests between tiers provisionally. It
records the best recent step time, demotes the largest resident whose move the
model predicts pays, waits for the step time to settle, and undoes the move if latency rose.
Each undo doubles a back-off, so the same move is not retried at once.

\begin{algorithm}[t]
\caption{Admission: executing the capacity model's decision, once per
scheduling step.}
\label{alg:admit}
\Input{profile $(F, c, \delta, \Xlink, \btok)$; KV memory $\Mkv$;
  waiting queue $\mathcal{W}$; running set $\mathcal{R}$}
\Output{a tier for every request in $\mathcal{R}\cup\mathcal{W}$}
\BlankLine
\Proc{\textsc{Admit}$(\mathcal{W}, \mathcal{R})$}{
  $T_0 \leftarrow$ mean step time over rider-free steps\;\label{alg:t0}
  $\rmin \leftarrow$ capacity model at $T_0$\cmt{Eq. \ref{eq:decision}}\label{alg:model}
  $\mathit{bytes} \leftarrow \btok \sum_{i \in \mathrm{riders}(\mathcal{R})} S_i$;\quad
  $n \leftarrow |\mathrm{riders}(\mathcal{R})|$;\quad
  $\mathcal{N} \leftarrow \emptyset$\;
  \ForEach{$q \in \mathcal{W}$ \textnormal{by context, smallest first}}{\label{alg:res}
    \lIf{$q$ \textnormal{fits in free HBM}}{$\mathit{tier}(q) \leftarrow$ \textsf{resident}}
  }
  \ForEach{\textnormal{remaining} $q \in \mathcal{W}$ \textnormal{by context, largest first}}{\label{alg:order}
    \eIf{$n + 1 \ge \rmin$ \textnormal{and}
         $\Theta(\mathit{bytes} + S_q\btok,\, n+1) \le \Theta(\mathit{bytes}, n)$}{\label{alg:knee}
      defer $q$\cmt{past the knee, no longer pays}
    }{
      $\mathcal{N} \leftarrow \mathcal{N}\cup\{q\}$;\quad
      $\mathit{bytes} \leftarrow \mathit{bytes} + S_q\btok$;\quad
      $n \leftarrow n+1$\;
    }
  }
  \eIf{$|\mathrm{riders}(\mathcal{R})| + |\mathcal{N}| < \rmin$}{\label{alg:commit}
    defer all of $\mathcal{N}$\cmt{cannot repay F}
  }{
    $\mathit{tier}(q) \leftarrow$ \textsf{rider} for all $q \in \mathcal{N}$\;
  }
}
\BlankLine
\Proc{\textsc{Migrate}$(\mathcal{R})$}{
  \If{\textnormal{a probe on $d$ has settled}}{
    \If{$\mathrm{ITL} > (1+\epsilon)\cdot\mathit{base}$}{
      promote $d$;\quad $\mathit{backoff} \leftarrow 2\,\mathit{backoff}$\;
    }
    \Return\;
  }
  \If{\textnormal{HBM is full and $\mathcal{W}$ is not empty}}{\label{alg:migr}
    $d \leftarrow$ largest resident whose demotion $\Theta$ predicts pays\;
    $\mathit{base} \leftarrow \min(\textnormal{recent ITL})$\cmt{not the mean}
    demote $d$; open a probe on $d$\;
  }
}
\end{algorithm}

\Cref{alg:admit} states the controller. $\Theta(\mathit{bytes}, n)$ is the
predicted throughput, $(B + n)/T$ with $T$ from \cref{eq:step} for $n$ riders
carrying $\mathit{bytes}$ ($T = T_0$ when $n = 0$). \textsc{Admit} places new
requests in two passes: residents smallest first while HBM has room, then
riders largest first while each still raises $\Theta$. The riders are committed only if there are at least $\rmin$ of
them.
\textsc{Migrate} demotes the largest resident when HBM is full and requests are
waiting, which makes room for smaller ones, and it treats every move as
provisional.

\section{Implementation}\label{sec:impl}

\paragraph{Prototype.} \sysname{} is a fork of vLLM's V1 engine at upstream
commit \texttt{b89275d01}. The rider path is about 5{,}800 lines in nine
files. It touches the scheduler, the model runner and the FlashAttention
backend, and adds a host-pool module; no model code is modified. The prototype
runs on a single GPU, and the design is per GPU: under tensor parallelism each
GPU holds $1/N$ of the weights and of every request's KV and has its own link,
so the capacity model applies to each GPU separately. The engine runs in eager
mode, without CUDA-graph capture, and every baseline in this paper runs in the
same eager mode.

\paragraph{Engineering details.} The host copy of every rider's KV is pinned
memory, allocated once for all $L$ layers and viewed per layer. Pinning is what
lets each run be a single \texttt{cudaMemcpyAsync} straight into the slot: a
copy from pageable memory is staged through a driver buffer and blocks the
host. A single allocation lets the deferred scatter
(\cref{sec:rolling}) write every layer's new rows with two vectorised index
copies, one for $K$ and one for $V$, rather than $2L$, because a rider's row
in its extent is the same in every layer. The write-back needs no stream of
its own. Its device-to-host copies are issued non-blocking on the compute
stream behind one recorded event, and only the host-side scatter waits on that
event at the start of the next step. The second stream carries the
host-to-device prefetch alone.

\section{Evaluation}\label{sec:eval}

\sysname{} is meant for a GH200; the measurements in this paper are from an
A100. The evaluation therefore asks three questions. Does the capacity model
predict the measured step time? Does its decision admit the right number of
riders? And what does the model, so
tested, project for the target, and how much does that projection depend on
each of its inputs?

\subsection{Setup}

The rig is that of \S\ref{sec:ablation}: one A100-80 (PCIe, 25.1\,GB/s measured
host to device) serving Qwen2.5-32B in fp16 as a decode node, with the
handover emulated and every step checked to be pure decode. The model's
profile comes from runs with the transfer's bytes removed: a single resident,
contexts 512 to 14\,724, up to five riders. It gives
$c_{\mathrm{m}} = 0.50$\,ms, the attention slope of \cref{eq:cS}, and
$F = 5.0$\,ms. The contention coefficient comes from the microbenchmark of
\cref{fig:abl-contention}; on A100 the copies arrive over PCIe, so the model
uses the PCIe value, $\kappa = 4.55$.

\begin{figure}[t]
\centering
\includegraphics[trim=0.00bp 2.48bp 0.00bp 0.00bp]{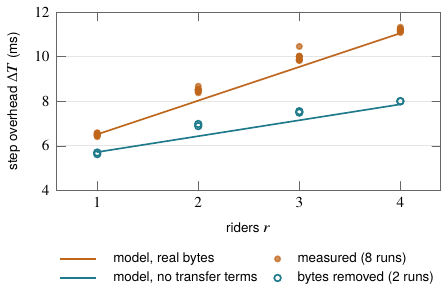}
\caption{\textbf{Predicted and measured step overhead.} A100-80,
Qwen2.5-32B, context 1024, one resident, link loaded up to 98\% of the step.
With real bytes the prediction is within 1.7\% of the measured step; without
the contention and first-layer terms of \cref{eq:cS} it falls on the
bytes-removed line, up to 6\% low.}
\label{fig:eval-pred}
\end{figure}

\subsection{Does the Model Predict the Step?}\label{sec:eval-pred}

We compare the prediction with eight runs with real bytes at context 1024,
one resident and one to four riders, from two jobs on different days: 32 step
times with the link carrying up to 98\% of a step. \Cref{fig:eval-pred} shows them against
the model's prediction. The mean error is $-0.5\%$ and the largest is 1.7\%
(0.9\,ms); the throughput gain each point implies is predicted within 1.7\%.
Both transfer terms are needed. Without the contention and first-layer terms
of \cref{eq:cS} the same profile predicts the bytes-removed runs, which it
matches within 1.1\%, and falls up to 6.1\% below the real one.

At sixteen residents and contexts 128 to 512 the model predicts the per-rider
cost $c$ with real bytes within 0.14\,ms (0.49, 0.47 and 0.83\,ms predicted
against 0.41, 0.56 and 0.97 measured), starting from that configuration's own
bytes-removed runs, whose $c$ itself varies by up to 0.3\,ms between repeats.
The baseline step $T_0$ computed from \cref{eq:cS} is within 0.6\% of the
measured one with one resident, at both 1024 and 14\,724 tokens, but 5\% low
with sixteen: per-request work beyond the weight and KV reads is not in the
equation. This is why the method measures $T_0$ on the node rather than
computing it (\S\ref{sec:opoint}), and why the projection below varies it.

\subsection{Does the Decision Admit the Right Riders?}\label{sec:eval-knee}

The decision of \cref{eq:decision} admits the last rider that hides or the
first that is partly exposed, whichever gives more throughput. We test it at
context 1024 with one resident, running zero to six riders. Four riders lie
on the line of \cref{eq:law}. From the fifth on, the step is the link time
plus a tail: $\delta = 6.8$\,ms at five riders and 7.5\,ms at six. With that
tail, \cref{eq:step} gives 88.4, 96.7 and 94.9 tokens/s at four, five and six
riders, against 88.4, 96.7 and 94.8 measured. $F$, $c$ and $\delta$ come from
the same runs, so the agreement is partly by construction. What the decision
adds is the count: it picks five riders, the measured best. Both of the knee's
terms are needed. Without the riders' own step time, admitting only riders
that hide behind $T_0$ stops at four, 8\% lower. Without $\delta$, the knee
moves to 5.3 riders and the decision picks six, 2\% lower; the measured knee
is 4.6, where \cref{eq:step} with $\delta$ places it. We have not decomposed $\delta$.
The projection carries the A100 value to the GH200 unchanged, which is
conservative if the tail shrinks with the step (\S\ref{sec:eval-proj}).

\subsection{What the Model Projects}\label{sec:eval-proj}

\begin{table}[t]
\centering\small\setlength{\tabcolsep}{4pt}
\caption{\textbf{Sensitivity of the projection} at the operating point of
\S\ref{sec:opoint} (Qwen2.5-72B, fp8 weights, 16-bit KV, GH200, context
14\,724, $B{=}3$, $r{=}4$): each row changes one input of the model.}
\label{tab:sens}
\begin{tabular}{@{}l r r r r@{}}
\toprule
Input changed & $c$ (ms) & $r$ & gain & $\eta$ \\
\midrule
none (the model as stated)                  & 3.93 & 4 & $1.37\times$ & 3.5 \\
tail $\delta$ scaled with the step, 4.7\,ms   & 3.93 & 4 & $1.42\times$ & 4.0 \\
tail $\delta = 10$\,ms                        & 3.93 & 3 & $1.32\times$ & 3.0 \\
copies cost HBM nothing, $\kappa = 0$         & 2.65 & 3 & $1.44\times$ & 4.2 \\
$\kappa = 0.89$ (DAK's GH200 figure)         & 3.73 & 4 & $1.37\times$ & 3.5 \\
$\kappa = 1.5$                                & 4.46 & 4 & $1.36\times$ & 3.5 \\
weight-read time $\pm 5\%$                    & 3.93 & 4 & $1.31$--$1.42\times$ & 3.0--4.1 \\
KV read at 50\% of peak, not 64\%             & 4.46 & 4 & $1.39\times$ & 3.7 \\
$F = 3.6$\,ms (16-resident profile)           & 3.93 & 4 & $1.37\times$ & 3.5 \\
$F = 6.3$\,ms (1-resident profile)            & 3.93 & 4 & $1.37\times$ & 3.5 \\
only riders that hide behind $T_0$            & 3.93 & 2 & $1.20\times$ & 1.9 \\
\bottomrule
\end{tabular}
\end{table}

Applied to the target with the GH200's bandwidths, the model gives
$1.37\times$ at context 14\,724, and $\eta = 3.5$: the link's 10.5\% of added
bandwidth buys 37\% more throughput (\S\ref{sec:opoint}).
\Cref{tab:sens} varies each input over the range our measurements leave open.
The gain stays between $1.31\times$ and $1.44\times$, and $\eta$ between 3.0
and 4.2, above the bound of 1 that using the link to read the same requests
faster cannot exceed. Past the knee the link sets the step, so the inputs that
matter are the ones that set how long the step lasts and how much of it the
transfer cannot overlap: the weight-read time and the tail $\delta$. The fixed
cost, which dominated when only hidden riders were admitted, now moves the gain
by less than 0.01, and so does the contention coefficient across the range
measured for it, from DAK's GH200 figure~\cite{dak} to 1.5; only copies that
cost HBM nothing at all would lift it to $1.44\times$. Admitting only the riders
that hide behind $T_0$ would give $1.20\times$.

\begin{figure}[t]
\centering
\includegraphics[trim=0.00bp 0.00bp 0.00bp 0.10bp]{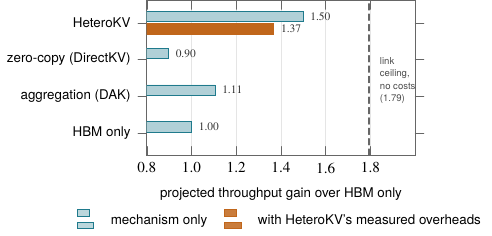}
\caption{\textbf{Projected gain by design}, at the operating point of
\S\ref{sec:opoint} on a GH200 (context 14\,724, three residents). Each bar is
the capacity model applied to the mechanism each paper describes, not a model
of that system. Aggregation reads the same batch faster and is bounded by
$1+\Xlink/BW$. Zero-copy of every request's KV is bounded by the link, $\Xlink/(S\btok)$
requests per unit time. \sysname{} adds requests over the link, with the
rider count of \cref{eq:decision}. The light bar omits implementation
overheads; the dark bar adds \sysname{}'s measured $c_{\mathrm{m}}$ and
$F$.}
\label{fig:compare}
\end{figure}

\Cref{fig:compare} places this projection beside the other ways of using the
link, each modelled from the mechanism its paper describes. Reading the same
batch over HBM and the link together~\cite{dak} is bounded by
$1+\Xlink/BW = 1.105\times$, even if its copies cost nothing. Keeping every
request's KV in host memory and reading it over the link~\cite{directkv}
serves at most $\Xlink/(S\btok)$ requests per unit time, 0.90 of what HBM alone
serves at this context. Riders use the link to add requests instead, and
reach $1.37\times$ after their overheads. The ceiling, $1.79\times$, is
what any design that adds KV over the link could reach if moving and
attending it cost nothing.

\section{Analysis}\label{sec:analysis}

\subsection{What Each Building Block Is Worth}\label{sec:ablation}

\paragraph{Setup.} All ablations run on one A100-80 (PCIe) serving
Qwen2.5-32B-Instruct in fp16 ($L{=}64$ layers, KV blocks of 16 tokens, a rolling window
of $k{=}2$ layer-slots). Block size 16 is the engine default. Two slots are
the minimum for prefetching one layer ahead; we tested windows of 4 and 8
slots, found the same step times at every rider count, and use $k{=}2$. The node is a decode node with the handover emulated:
each rider's KV is delivered into host DDR through the KV connector before the
rider is admitted, as it would arrive from a prefill node. Every step of every
retained measurement is checked to be pure decode --- no prefill tokens, no
waiting requests, a constant running set --- and a rider count with any impure
step is discarded, not corrected. Each rider count is run five times.

\paragraph{Method.} A run holds a fixed cohort of residents and adds riders
one at a time; $\Delta T(r)$ is the step time with $r$ riders minus the
step time with none. We fit $\Delta T = F + c\,r$ (\S\ref{sec:model}) by least
squares over the rider counts whose transfer time is at most a third of the
step, so that the fit stays below the knee: a fit across the knee raises the
slope and lowers the intercept together. An \emph{ablation arm} removes one
mechanism and keeps every other launch, hook, event and stream ordering, so the
difference between arms is that mechanism and nothing else. Each arm is a
runtime switch of the same binary, not a separate build. The two arms of a pair run in the same job
wherever the figure says so.
\emph{Run-to-run noise.} Repeating a configuration within one job moves $c$ by
0.03\,ms and $F$ by 0.04\,ms. Repeating it in a different job can move $F$ by up
to 0.5\,ms, because the job's starting state differs. We therefore plot repeats
as separate series, compare arms within one job where possible, and treat any
difference in $F$ below 0.5\,ms as noise.

\begin{figure*}[t]
\centering
\includegraphics[trim=0.00bp 0.00bp 1.54bp 0.00bp]{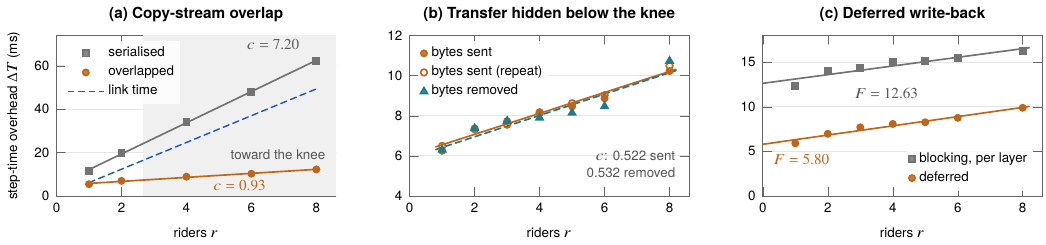}
\caption{\textbf{Per-step overhead $\Delta T$ against rider count}, one A100-80
(PCIe), Qwen2.5-32B, 16 residents. Points are measured; lines are the fit
$\Delta T = F + c\,r$, whose slope is $c$ and whose intercept is $F$.
(a)~Context 512: with the copy stream serialised, $\Delta T$ tracks the link
time; overlapped, it does not. The grey region is past one third of the knee, so
the overlapped slope there is an upper bound on $c$. (b)~Context 128, every point
below the knee: removing the bytes while keeping every launch leaves the slope
unchanged, so the transfer is hidden and $c$ is exposed host work. The two
filled/open series are repeats of one configuration. (c)~Context 128: a blocking
device-to-host copy per layer against the deferred write-back; the two lines are
parallel, so the write path is a fixed cost and lives in $F$.}
\label{fig:abl-law}
\end{figure*}

\paragraph{Rolling layer cache: the transfer is hidden, not merely
shortened.} \Cref{fig:abl-law}a is a sanity check of the harness rather than a
claim: it removes the copy stream's overlap by serialising it with compute, the
baseline any prefetching design improves on. A rider then costs 7.20\,ms of step time against 6.17\,ms of
link time: the transfer is fully exposed, plus its bookkeeping. With the
overlap, the same run costs 0.93\,ms per rider, and that slope is an upper
bound, since it includes counts approaching the knee. \Cref{fig:abl-law}b says
what is left below the knee, at light load. Removing the bytes while keeping
every launch moves $c$ from 0.522 to 0.532\,ms, inside the noise: with the link
busy for under a fifth of the step, the rider's transfer costs nothing, and $c$
is the host work around it.

\begin{figure}[t]
\centering
\includegraphics[trim=0.00bp 0.00bp 4.18bp 0.80bp]{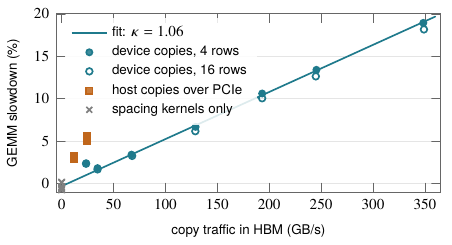}
\caption{\textbf{Copies into HBM slow the decode step's GEMMs in proportion to
their traffic.} A100-80, one decode step's weight GEMMs at Qwen2.5-32B shapes
(15.6\,GB of weights read at 1.49\,TB/s), timed while a second stream copies
into HBM at a controlled rate; a device copy counts its read and its write.
The slope is $\kappa = 1.06$ in units of HBM peak. Copies from the host over
PCIe cost about four times more per byte.}
\label{fig:abl-contention}
\end{figure}

\paragraph{Landing the bytes in HBM is not free.} At higher load the bytes
cost something. At context 1024 with the link busy for up to 98\% of the step,
real bytes raise $c$ from 0.76 to 1.59\,ms over the same run with the bytes
removed, two arms interleaved in one job; at contexts 256 and 512 the
increase is 0.29 and 0.53\,ms, in proportion to the bytes. The transfer still
hides; what it takes is HBM bandwidth. \Cref{fig:abl-contention} isolates
this outside the engine: the decode step's weight GEMMs, timed while a second
stream copies into HBM at a controlled rate, slow down linearly in the copy's
traffic, by $\kappa = 1.06$ times its share of HBM peak bandwidth. This is the
contention term of \cref{eq:cS}. The exposed first layer of \cref{eq:cS}
adds to it, visible in a trace as each rider's first-layer copy on the
compute stream, and the deferred write-back grows slightly with real bytes.
Priced at the PCIe rate, the three account for 0.71 of the 0.83\,ms;
\S\ref{sec:eval} tests the same terms as a prediction. Copies from the host over PCIe cost about four times
more per byte than device copies, so the A100 link is a pessimistic case; the
projection uses $\kappa = 1.06$, consistent with the up to 10\% that DAK
reports for background copies on GH200 (\S\ref{sec:profile}).

\paragraph{The deferred write-back is a fixed cost, and halves it.}
\Cref{fig:abl-law}c replaces the deferred write-back with a blocking
device-to-host copy per layer. The two lines are parallel ($c$ 0.49 and
0.52\,ms) and their intercepts differ by 6.8\,ms: the write path is paid once per
step regardless of rider count, and deferring it takes $F$ from 12.63 to
5.80\,ms. Each blocking copy took 71\,\textmu s to move one token's $K,V$ for
one layer, a few kilobytes that the link carries in about 0.16\,\textmu s. The
cost was the synchronisation, not the transfer.

\begin{figure}[t]
\centering
\includegraphics[trim=0.00bp 0.00bp 0.00bp 0.00bp]{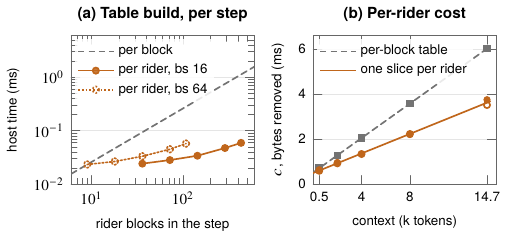}
\caption{\textbf{Step-invariant addressing removes the per-block term.}
A100-80, Qwen2.5-32B, P/D-emulated. (a)~Host time to build the step's rider
block table, context 512, 1--12 riders at two block sizes. A $4\times$ change
in block count moves it by under 6\%: the cost follows riders, not blocks. The
dashed line is the per-block table it replaced, at its measured 2.6\,\textmu s
per block. (b)~Per-rider cost $c$ with the bytes removed (so every point is
below the knee), one resident; open and filled markers are two repeats in one
job, lines are least-squares fits. Both rise with context, because a rider's
attention reads its whole KV; the per-block table adds its build on top.}
\label{fig:abl-addr}
\end{figure}

\paragraph{Step-invariant addressing removes the per-block term.}
\Cref{fig:abl-addr}a times the host work of building the step's rider block
table. Built one entry per rider block, it costs 2.6\,\textmu s per block per
step, so one rider at context 14\,724 costs 2.38\,ms, and the step grows by the
same 2.38\,ms: the build sits wholly on the critical path. Built one slice per
rider, the table costs 0.03--0.045\,ms per step at every context, and
quadrupling the block size --- a $4\times$ change in block count at the same
riders --- moves it by 2--6\%. \Cref{fig:abl-addr}b carries this to the
per-rider cost $c$, measured with the bytes removed so that no context is past
the knee. With one slice per rider, $c = 0.50 + 0.21$\,ms per thousand tokens.
The slope is not addressing: a resident adds 0.20\,ms per thousand tokens to
$T_0$, so the rider pays for its attention what a resident pays, and the
intercept is the mechanism, $c_m$ of \cref{eq:cS}. With the per-block table the
slope is 0.37\,ms per thousand, $1.8\times$ steeper, and at the target context
$c$ is 6.0\,ms against 3.5--3.75\,ms.

\paragraph{Two arms not plotted.} The host layout is what lets each contiguous
run be one copy: with $K$ and $V$ interleaved, every run became a host-side
gather, 10{,}096\,ms against 39\,ms in one benchmark. And in today's two-call
attention, masking each rider row of the first call to a single key was worth
22\% of wall time on A100.

\begin{table}[t]
\centering\small
\caption{\textbf{The blocks carried to the target}: Qwen-72B fp8 on a GH200 at
context 14\,724 (\S\ref{sec:opoint}), projected from the measured
coefficients ($T_0 = 31.0$\,ms, $B = 3$, $T_0/B = 10.33$\,ms, 11.5\,ms of
link per rider, $\delta = 6.8$\,ms), with the rider count $r$ of
\cref{eq:decision}. Every $c$ includes the rider's attention,
1.88\,ms at this context, the HBM bandwidth its copy takes, 1.28\,ms, and its
exposed first layer, 0.14\,ms (\cref{eq:cS}).}
\label{tab:ladder}
\setlength{\tabcolsep}{4pt}
\begin{tabular}{@{}l r r r r r@{}}
\toprule
State & $c$ (ms) & $F$ (ms) & $\rmin$ & $r$ & gain \\
\midrule
first build$^{*}$        & 11.97 & 13.44 & --- & 0 & gate fails \\
+ addressing             & 4.94 & 13.44 & 3 & 6 & $1.23\times$ \\
+ deferred write-back    & 4.94 &  5.90 & 2 & 5 & $1.28\times$ \\
shipped$^{\dagger}$      & 3.93 &  4.24 & 1 & 4 & $1.37\times$ \\
\bottomrule
\end{tabular}
\\[2pt]
{\footnotesize $^{*}$The first build's per-rider cost grew with context, so it
is evaluated at this context. $^{\dagger}$Two changes, not one: $c$ re-measured
below the knee (no code change), and $F$ after removing per-layer flushes of the
deferred write-back.}
\end{table}

\paragraph{The ladder.} \Cref{tab:ladder} carries each block to the target
through the capacity model. As first built, a rider cost more than a token is
worth, so the gate failed and no rider count could pay at any bandwidth.
Addressing passed the gate. With the fixed cost still at 13.4\,ms, break-even
needed three riders, and riders paid only because the long step that cost
produces lets six of them ride: $1.23\times$. The deferred write-back cut the
fixed cost to 5.9\,ms, and the shipped coefficients reach $1.37\times$ with
four. Each cut lowers the step, so fewer riders fit before the link sets it,
but each of them is worth more. Admission (\cref{alg:admit}) turns any failing state into $1.00\times$
rather than a loss, by admitting no riders.

\Cref{tab:ladder} is a projection to GH200 from coefficients measured on A100;
\S\ref{sec:eval} tests the model's predictions on A100 and gives the
projection's sensitivity to each coefficient.

\section{Related Work}\label{sec:related}

\begin{figure}[t]
\centering
\includegraphics[trim=0.00bp 0.00bp 0.00bp 0.00bp]{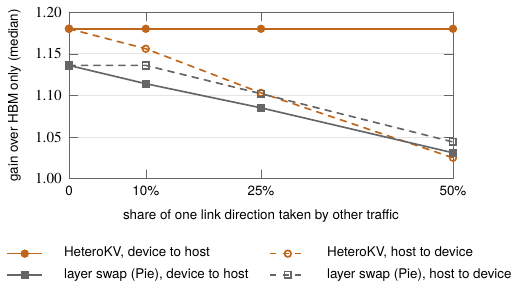}
\caption{\textbf{Gain under background link traffic.} Simulated decode on a
GH200 in steady state, median over 36 workloads (Qwen2.5-72B with 16-bit or
fp8 KV and Qwen2.5-32B, four context distributions, outputs of 128 to 2048
tokens).
Other work takes a share of one link direction. Layer swap writes every
swapped layer back, so it needs both directions and loses gain to traffic in
either. Riders read host to device and write back only the new token, so
traffic in the other direction leaves them unchanged, while traffic in their
own direction costs them more than it costs layer swap.}
\label{fig:linkload}
\end{figure}

\paragraph{Swapping KV through HBM.} FlexGen places weights, KV and
activations across GPU, CPU and disk for offline, latency-insensitive
batches~\cite{flexgen}. Pie moves a share of every request's layers to host
memory, prefetches them through HBM buffers ahead of use and swaps each back
out after use, and grows that share online while the swap still hides behind
compute~\cite{pie}. Pie is the closest prior design: it grows the batch past
HBM, and it is bounded by the same per-step link budget as riders.
\sysname{} differs in the unit of placement, the request rather than the
layer. No resident pays the link, a rider's window is a cache rather than a
swap area, and only one token per layer returns to the host, so each moved
byte crosses HBM once and the link's device-to-host direction stays nearly
idle. That direction is rarely the decode step's alone: saving KV for reuse,
preemption and co-located work all write to the host, and Pie notes that such
traffic ``can occur unpredictably due to concurrent tasks''~\cite{pie}. We
simulate both designs in steady state over 36 workloads, with Pie modelled
from its own description (write-back, a swap-out at 371 rather than
419\,GB/s, a two-layer swap buffer) and given an ideal split, our overheads
and the same rule of admitting only what hides (\cref{fig:linkload}). With no
other traffic, riders lead by a median of 3.4\%. As traffic toward the host
grows, layer swap loses most of its gain and riders keep theirs: at half that
direction taken they lead in every workload, by a median of 11.7\%. Traffic
toward the device cuts the other way, since riders depend on that direction
alone; at the same load they trail by a median of 1.3\%. The axes are
orthogonal: a layer split could run inside the resident tier.

\paragraph{Reading host memory from the kernel.} DirectKV keeps all KV in
CPU memory and has the attention kernel read it directly, tiling through
shared memory to approach HBM-resident performance without staging
buffers~\cite{directkv}. It changes the execution path, not the policy: by its
own account it ``does not change scheduling, batching, or KV-management
policies''~\cite{directkv}. A zero-copy kernel could serve as the rider path
behind \sysname{}'s tier interface.

\paragraph{Concurrent work.} Concurrent with our work, DAK gives the GPU
direct access to host memory through Hopper's Tensor Memory
Accelerator~\cite{dak}. Its attention kernel partitions the KV cache along
the batch dimension, keeping a subset of requests in HBM and the rest in host
memory, so both tiers serve one batch. The split is an input: DAK derives a
global offload ratio from what does not fit in HBM and distributes it across
operations, and it is evaluated on offline batched inference~\cite{dak}.
DAK argues that prefetching into HBM introduces HBM contention, squanders
capacity and leaves pipeline bubbles~\cite{dak}. \sysname{} prefetches, and
each of the three is a measured term here: the contention is $\kappa$ in the
capacity model (\S\ref{sec:ablation}); a rider's window holds $k/L$ of its KV,
2.5\% at the target; and the transfer that does not hide is the first layer,
$1/L$ of it (\S\ref{sec:eval-pred}), plus any rider that admission lets run
past the knee because it still pays (\S\ref{sec:eval-knee}). Direct access has its own cost: DAK
observes that unconstrained host accesses ``stall the GPU's local HBM
accesses'' and adds congestion control~\cite{dak}.
BOOST places a fixed fraction of every request's KV heads in host memory, in
proportion to the two tiers' bandwidths, so that each wave of thread blocks
reads both tiers at once~\cite{boost}; it rejects placing whole requests on
the host tier because long requests could land there and raise tail
latency~\cite{boost}. \sysname{} makes the split a runtime decision instead.
Every step, a capacity model fed by a measured step time chooses how many and
which whole requests ride, and admission prefers long requests because the
link charges by the byte. Residents keep the engine's stock attention kernel.

\paragraph{Moving attention off the GPU.} NEO offloads part of attention and
its KV to the host CPU and balances the two with asymmetric
pipelining~\cite{neo}; its gain shrinks as the GPU grows stronger relative to
the CPU. Model--attention disaggregation runs attention on separate
memory-optimised devices~\cite{lamina}. \sysname{} keeps all compute on the
GPU and uses the host only as memory.

\paragraph{Fetching less.} InfiniGen prefetches only the KV entries it
predicts the next layer will need~\cite{infinigen}, and ShadowKV keeps a
low-rank key cache on the GPU, offloads values, and reconstructs a small
sparse set of KV pairs on the fly~\cite{shadowkv}. Both approximate attention
over a subset of the context; \sysname{} moves every byte and attention stays
exact. The two compose: fewer bytes per rider would let the link carry more
riders.

\paragraph{Caching KV for reuse.} LMCache moves KV out of the engine so other
engines and later queries can reuse it, across GPU, CPU, storage and
network~\cite{lmcache}. Mooncake builds a disaggregated KV cache from the
cluster's CPU, DRAM and SSD~\cite{mooncake}, and CachedAttention keeps the KV
of past conversation turns to avoid recomputing it~\cite{cachedattention}.
These systems store KV for the next prefill. \sysname{} serves active decode
from host memory; the KV it receives on a decode node could come from such a
store.

\clearpage
\end{document}